\documentclass{article}

\usepackage{microtype}
\usepackage{graphicx}
\usepackage{subcaption}
\usepackage{booktabs}

\usepackage{hyperref}

\usepackage[preprint]{arxiv}

\usepackage{amsmath}
\usepackage{amssymb}
\usepackage{mathtools}
\usepackage{amsthm}

\usepackage[capitalize,noabbrev]{cleveref}

\theoremstyle{plain}

\theoremstyle{definition}

\theoremstyle{remark}

\usepackage[textsize=tiny]{todonotes}

\icmltitlerunning{PrecisionProbe: Detecting Silent Substitution in Open-Weight LLM APIs}

\begin{document}

\twocolumn[
  \icmltitle{PrecisionProbe: Detecting Silent Substitution in Open-Weight LLM APIs}

  \icmlsetsymbol{equal}{*}

  \begin{icmlauthorlist}
    \icmlauthor{Yixin Tan}{tit}
    \icmlauthor{Jiayang Liu}{ntu}
    \icmlauthor{Lu Sun}{tu}
    \icmlauthor{Siew Kei Lam}{ntu}
    \icmlauthor{Zheng Li}{sdu}
    \icmlauthor{Rui Wen}{tit}

  \end{icmlauthorlist}

  \icmlaffiliation{tit}{Institute of Science Tokyo}
  \icmlaffiliation{ntu}{Nanyang Technological University}
  \icmlaffiliation{tu}{Tohoku University}
  \icmlaffiliation{sdu}{Shandong University}
  
  \icmlcorrespondingauthor{}{}

  \icmlkeywords{Machine Learning, ICML}

  \vskip 0.3in
]

\printAffiliationsAndNotice{} 

\begin{abstract}
Third-party APIs increasingly serve open-weight language models, yet users cannot verify whether providers silently replace advertised models with cheaper quantized, pruned, fine-tuned, or distilled variants, undermining reproducibility and fair billing.
Detecting subtle substitutions such as 8-bit quantization is challenging because ordinary prompts typically yield large next-token logit margins, making greedy predictions insensitive to small perturbations.
We present PrecisionProbe, a text-only audit that constructs candidate-aware probes near next-token decision boundaries using local copies of the advertised model and a candidate substitute.
To account for benign serving variations, PrecisionProbe calibrates its rejection rule against an enrolled family of legitimate full-precision configurations.
With only 30 one-token queries, PrecisionProbe achieves 100\% detection of matched bnb-INT8 substitution across four models and 88\%--100\% detection against unseen quantization schemes, with a maximum false rejection rate of 0.027\% across 21 unseen full-precision configurations per model.
The same INT8-specific probes also transfer to FP8 and 4-bit quantization, substantial pruning, and LoRA fine-tuning without additional optimization or recalibration.
\end{abstract}

\section{Introduction}

\begin{figure}[t]
\centering
\includegraphics[width=\columnwidth]{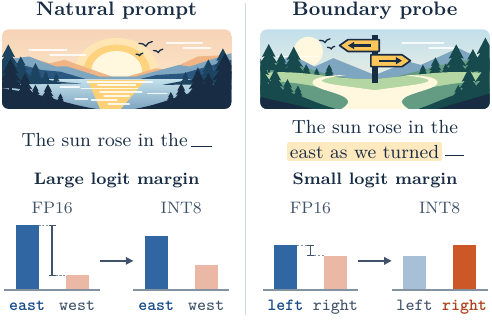}
\caption{
\textbf{Why boundary probes reveal silent substitution.}
The highlighted continuation narrows the logit margin
between two candidate tokens, allowing the same numerical
perturbation to flip the greedy next-token prediction.
}
\label{fig:teaser}
\end{figure}

Open-weight language models are increasingly accessed through third-party APIs. Although their weights are public, API users cannot inspect the weights, numerical precision, or serving stack that actually processes their requests. A provider may therefore advertise a full-precision model while silently serving a cheaper quantized, pruned, fine-tuned, or distilled variant. Such substitution can undermine reproducibility, reliability, safety, and fair billing. This risk already appears in practice. Model Equality Testing~\citep{GLG25} found that $11$ of $31$ commercial Llama-3/3.1 endpoints deviated from the reference weights, with several showing greater deviations than an entirely different model \citep{GLG25}. Quantization may also conceal behaviors that appear only in low-precision models \citep{EVSHV24}. We therefore ask whether an auditor with a trusted local copy of the advertised model can determine, from text alone, whether an endpoint is serving a legitimate full-precision deployment.

A natural approach is to compare the endpoint's outputs with those of the trusted local model on ordinary prompts \citep{CSZS25,GLG25,ZYQZTMMPN25}. This can detect coarse substitutions that change behavior broadly, such as heavy pruning, instruction tuning, or replacement with a much smaller model. Subtle substitutions such as 8-bit quantization \cite{DLBZ22,FAHA23} are harder because they are designed to preserve high-confidence predictions. Model fingerprinting does not reliably solve this finer problem either. Fingerprints typically identify a model from stable output patterns that distinguish it from other models \citep{PKA25}. However, a full-precision model and its quantized variant share the same architecture, tokenizer, and most high-confidence outputs. An endpoint may therefore exhibit the correct model identity while still using a different numerical implementation. Identifying the advertised model is not the same as verifying how it is served.

A key limitation of existing audits is their reliance on prompts whose predictions are relatively insensitive to subtle numerical changes.
As illustrated in Figure~\ref{fig:teaser}, natural prompts often yield a large logit margin between the two most likely next tokens, leaving the greedy prediction (\texttt{east}) unchanged under INT8 quantization.
By appending a carefully selected continuation, we can narrow this margin and bring the prediction closer to a decision boundary, where the same perturbation can flip the greedy next token from \texttt{left} to \texttt{right}, exposing silent substitution through text-only access.
However, proximity to a decision boundary alone is insufficient, as benign variations in attention kernels or floating-point precisions may also trigger false rejections.
The key challenge is therefore to construct probes selectively sensitive to the targeted substitution while remaining stable across legitimate full-precision deployments.

We present PrecisionProbe, a text-only audit that addresses these two requirements. The auditor starts with the trusted full-precision model and a candidate substitute, such as a local bnb-INT8 version of the same model. PrecisionProbe uses candidate-aware discrete search to construct boundary prompts that separate their next-token decisions. Before auditing an endpoint, it also runs these prompts on approved full-precision implementations. These runs calibrate how much disagreement should be tolerated and how many token differences are required to reject an endpoint. During the online audit, PrecisionProbe sends deterministic one-token queries and rejects the endpoint only when its responses fall outside the variation observed across this family.

With 30 one-token queries, PrecisionProbe achieves 100\% detection of matched bnb-INT8 substitution and 88\%--100\% detection against unseen INT8 quantization schemes across four open-weight LLMs, with a maximum false rejection rate of only 0.027\% across unseen full-precision configurations.
Even with just two queries, detection reaches 97.4\%--100\% under the matched setting.
We further demonstrate that INT8-specific probes transfer to FP8 and 4-bit quantization, substantial pruning, and later-stage LoRA fine-tuning without additional optimization or recalibration.

Our contributions are as follows.
\begin{itemize}
    \item We propose PrecisionProbe, a query-efficient, text-only auditing framework for detecting subtle model substitutions in open-weight LLM APIs using deterministic one-token outputs, without requiring log-probabilities or provider cooperation.

    \item We introduce a candidate-aware discrete search that constructs boundary probes selectively sensitive to targeted substitutions. 
    We combine stability filtering with statistical calibration to account for benign variations across legitimate full-precision deployments.

    \item We demonstrate that PrecisionProbe achieves 100\% detection of matched INT8 substitution across four LLMs with only 30 one-token queries. 
    We further establish its generalization to unseen INT8 deployments and characterize its transferability to other quantization formats, pruning, and fine-tuning.
\end{itemize}

\section{Related Work}
\noindent\textbf{Natural-prompt model-substitution audits.}
Prior work audits model substitution by comparing an endpoint with a trusted reference on natural or benchmark prompts.
Representative approaches include MMD-based two-sample tests over completion distributions \citep{GLG25}, rank-based uniformity tests over sampled completions \citep{ZYQZTMMPN25}, and evaluations of text-output classifiers and greedy-completion matching \citep{CSZS25}.
These approaches can detect coarse substitutions, but subtle variants such as 8-bit quantization may produce weak, model-dependent signals that are costly to estimate from ordinary prompts.
PrecisionProbe instead uses deterministic one-token queries near next-token decision boundaries, where candidate-induced perturbations are more likely to flip the greedy token.

\noindent\textbf{Active fingerprinting and adversarial probes.}
Active fingerprinting constructs specialized queries for model identification or verification.
LLMmap \citep{PKA25} uses a fixed set of crafted queries, while TRAP \citep{GULYO242} uses GCG-optimized suffixes to elicit a predefined response from a reference model.
These methods primarily identify or verify model identity, whereas silent substitution may retain the same architecture and tokenizer while changing the numerical implementation.
LLMPrint \citep{HJLAHHG26} optimizes fingerprint prompts whose first-token pairwise preferences remain robust to post-processing, including quantization; its objective is therefore robustness to quantization rather than sensitivity to it.
HSPI-BI \citep{ZFMZS25} constructs border inputs using PGD over one-hot token representations with argmax projection, which the authors report as unstable for LLMs.
PrecisionProbe instead uses the candidate's greedy token to guide discrete boundary search and calibrates the resulting probes across approved full-precision deployments to account for benign serving variation.

\noindent\textbf{Verification under stronger access assumptions.}
A complementary line of work assumes access to richer endpoint information, shared randomness, or provider-side evidence.
HSPI-LD \citep{ZFMZS25} identifies serving configurations from returned logits, while log-probability tracking \citep{CMTT26} detects endpoint changes from token log-probabilities.
Token-DiFR \citep{KRRMGW25} compares endpoint generations with a trusted implementation under a shared sampling seed, while SVIP \citep{SLZJZ26} and TOPLOC \citep{OFPGJBRH25} require provider-returned hidden representations or hashes of intermediate activations. 
Hardware-assisted attestation and zero-knowledge verification \citep{ZZJZK26,SLZ24} provide stronger guarantees through trusted execution or cryptographic proofs.
However, these approaches require additional outputs, seed coordination, provider cooperation, or specialized infrastructure.
PrecisionProbe instead uses deterministic one-token outputs from a standard text interface and returns a calibrated rejection decision, rather than a cryptographic proof of exact execution.

\begin{figure*}[t]
\centering
\includegraphics[width=0.95\textwidth]{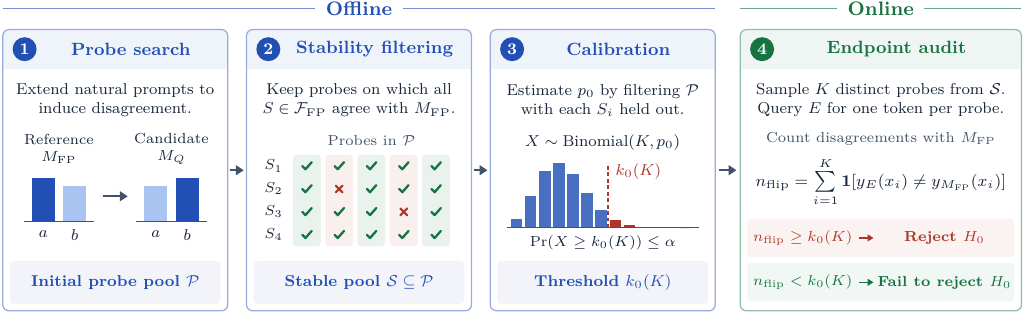}
\caption{
\textbf{Overview of PrecisionProbe.}
\textbf{Offline}, the auditor constructs candidate-aware boundary probes, filters unstable probes using the enrolled full-precision family $\mathcal{F}_\mathrm{FP}$, and calibrates the rejection threshold $k_0(K)$.
\textbf{Online}, the auditor samples $K$ distinct probes from the stable pool $\mathcal{S}$, queries the endpoint for one token per probe, and rejects $H_0$ if $n_\mathrm{flip} \geq k_0(K)$.
}
\label{fig:method}
\end{figure*}

\section{Problem Statement}
\label{sec:problem-statement}

\noindent\textbf{Audit Setting.}
We study silent model substitution in open-weight LLM APIs.
A model provider exposes an API endpoint that claims to serve a publicly available LLM in full precision.
An auditor seeks to verify this claim through black-box interactions with the endpoint.

\noindent\textbf{Auditor Capabilities.}
The auditor has trusted access to the full-precision weights of the advertised model and a bounded number of black-box queries to the endpoint.
The auditor observes only the generated text under deterministic greedy decoding, without access to logits or token probabilities.
The auditor may also construct candidate substitutes, such as quantized variants, to guide probe construction.

\noindent\textbf{Provider Behavior.}
We consider a provider that may silently serve a computationally cheaper substitute for the advertised model, such as a quantized variant, to reduce inference costs or accommodate resource constraints.
The provider maintains a fixed serving configuration throughout an audit session and processes audit queries in the same manner as ordinary user queries.

\noindent\textbf{Audit Objective.}
Legitimate full-precision deployments of the same model may produce different outputs due to variations in attention kernels, floating-point formats, batching, model reloads, or inference engines~\cite{KRRMGW25,ZFMZS25}.
We therefore consider a family of approved full-precision serving configurations, $\mathcal{F}_{\mathrm{FP}}=\{S_1,\ldots,S_m\}$, that the auditor regards as legitimate deployments of the advertised model. 
Given a query budget $K$, the auditor aims to determine whether the endpoint's behavior is consistent with $\mathcal{F}_{\mathrm{FP}}$.
Let $E\sim S$ denote behavioral consistency between the endpoint $E$ and a serving configuration $S$.
We formulate the audit as a hypothesis test:
\[
\begin{aligned}
H_0 &: E \sim S
       \quad \text{for some } S \in \mathcal{F}_{\mathrm{FP}}, \\
H_1 &: E \not\sim S
       \quad \text{for all } S \in \mathcal{F}_{\mathrm{FP}}.
\end{aligned}
\]

Rejecting $H_0$ provides evidence of silent model substitution.
Failure to reject $H_0$ indicates insufficient evidence to distinguish the endpoint from the approved full-precision family.
The audit does not establish exact implementation identity or identify the substitution recipe.

\section{PrecisionProbe}
\label{sec:method}

PrecisionProbe detects subtle model substitutions through candidate-aware boundary probes and a calibrated disagreement test.
As illustrated in Figure~\ref{fig:method}, PrecisionProbe operates in two stages.
\textbf{Offline}, the auditor constructs probes using a local full-precision reference $M_{\mathrm{FP}}$ and a candidate substitute $M_Q$, then filters unstable probes and calibrates a rejection threshold $k_0(K)$ using $\mathcal{F}_{\mathrm{FP}}$.
\textbf{Online}, the auditor issues $K$ one-token queries and rejects $H_0$ if at least $k_0(K)$ predictions disagree with $M_{\mathrm{FP}}$.

\subsection{Candidate-Aware Boundary Probe Construction}
\label{sec:probe-construction}

\noindent\textbf{Probe construction objective.}
For a prompt $x$, a token $v\in\mathcal{V}$, and any serving configuration $M$, let $z_v^M(x)$ denote the next-token logit assigned to $v$.
The greedy next-token prediction is
\[
y_M(x)=\arg\max_{v\in\mathcal{V}}z_v^M(x).
\]
We define the disagreement between $M$ and the reference $M_{\mathrm{FP}}$ as
\[
\mathrm{Dis}_M(x)=
\mathbf{1}\!\left[
y_M(x)\neq y_{M_{\mathrm{FP}}}(x)
\right].
\]

An ideal probe induces disagreement between the candidate substitute $M_Q$ and $M_{\mathrm{FP}}$ while preserving agreement across all approved full-precision configurations.
Following the principle of active hypothesis testing~\citep{C59}, we formulate probe construction as
\begin{equation}
\label{eq:dro}
\begin{aligned}
\max_{x\in\mathcal{X}}\quad
&\mathrm{Dis}_{M_Q}(x) \\
\mathrm{s.t.}\quad
&\mathrm{Dis}_S(x)=0,
\quad \forall S\in\mathcal{F}_{\mathrm{FP}},
\end{aligned}
\end{equation}
where $\mathcal{X}$ denotes the prompt space. We address this objective in two steps.
We first construct probes that are sensitive to the candidate substitution and then filter out those that are unstable across full-precision configurations.

\noindent\textbf{Candidate-aware boundary search.}
A small logit margin makes next-token predictions sensitive to numerical perturbations.
However, it does not guarantee that a particular substitution changes the prediction.
We therefore use the candidate substitute to guide the search toward decision boundaries where the two models are likely to disagree.

Let $P_{\mathrm{FP}}(v\mid x)$ denote the next-token probability assigned to $v$ by $M_{\mathrm{FP}}$.
We minimize the following candidate-aware loss:
\begin{equation}
\label{eq:loss}
\mathcal{L}_Q(x)=
\log P_{\mathrm{FP}}\bigl(y_{M_Q}(x)\mid x\bigr).
\end{equation}
Minimizing this loss reduces the probability that the reference assigns to the candidate's preferred token, encouraging the two models to produce different next-token predictions.

Since discrete tokens, we adapt the gradient-guided token optimization procedure of AutoDAN~\cite{zhu2023autodan} to our candidate-aware objective, yielding an initial pool $\mathcal{P}$ of readable boundary probes for subsequent stability filtering.
Implementation details are provided in Appendix~\ref{app:construction}.

\subsection{Calibrated Disagreement Test}
\label{sec:method-stages}

Candidate-sensitive probes may also trigger disagreements across legitimate full-precision deployments.
To reduce false rejections, PrecisionProbe filters unstable probes and calibrates a rejection threshold using the approved full-precision family $\mathcal{F}_{\mathrm{FP}}$.

\noindent\textbf{Stability filtering.}
Given the initial probe pool $\mathcal{P}$, the auditor
evaluates each probe across the approved full-precision
configurations.
For any subset $\mathcal{F}\subseteq\mathcal{F}_{\mathrm{FP}}$,
we define the stable probe pool as
\begin{equation}
\label{eq:stable-pool}
\mathcal{S}(\mathcal{F}) =
\left\{
x\in\mathcal{P}:
\mathrm{Dis}_M(x)=0,\,
\forall M\in\mathcal{F}
\right\}.
\end{equation}
The online audit uses the stable pool $\mathcal{S}=\mathcal{S}(\mathcal{F}_{\mathrm{FP}})$.
Since all enrolled configurations agree with
$M_{\mathrm{FP}}$ on $\mathcal{S}$, the auditor only
needs to compare the endpoint's predictions with
those of $M_{\mathrm{FP}}$.

\noindent\textbf{Offline calibration.}
By construction, all approved configurations exhibit
zero disagreement on $\mathcal{S}$.
However, unseen full-precision configurations may
still produce different predictions.
To account for such variations, we estimate the
disagreement rate through leave-one-configuration-out
calibration.

For each $M\in\mathcal{F}_{\mathrm{FP}}$, we exclude
$M$ from stability filtering and count its disagreements
on the resulting probe pool:
\begin{equation}
\label{eq:loo-calibration}
\begin{aligned}
\mathcal{S}_{-M}
&=\mathcal{S}(\mathcal{F}_{\mathrm{FP}}
\setminus\{M\}),\\
c_M
&=\sum_{x\in\mathcal{S}_{-M}}\mathrm{Dis}_M(x).
\end{aligned}
\end{equation}
We select the held-out configuration with the largest
disagreement count and compute the 95\% Wilson upper
confidence bound on its disagreement rate, denoted
by $p_0$.

Given a query budget $K$ and a nominal false rejection
level $\alpha$, we calibrate the rejection threshold
using a binomial model with disagreement probability
$p_0$.
Specifically, we choose the smallest integer $k_0$
satisfying
\begin{equation}
\label{eq:threshold}
\Pr(X\geq k_0)\leq\alpha,
\quad X\sim\mathrm{Binomial}(K,p_0).
\end{equation}
If no such threshold exists for $k_0\leq K$,
we set $k_0=K+1$, preventing rejection at the
given query budget.

\noindent\textbf{Online decision.}
The auditor uniformly samples $K$ distinct probes
from $\mathcal{S}$ without replacement and queries
the endpoint for one output token per probe under
greedy decoding.
Let $y_E(x)$ denote the token returned by the
endpoint $E$.
The auditor computes the total number of disagreements
with the local reference:
\begin{equation}
\label{eq:flip-count}
n_{\mathrm{flip}}=
\sum_{i=1}^{K}
\mathbf{1}\!\left[
y_E(x_i)\neq y_{M_{\mathrm{FP}}}(x_i)
\right].
\end{equation}
The auditor rejects $H_0$ if $n_{\mathrm{flip}}\geq k_0$ and otherwise fails to reject $H_0$. 

The entire online audit requires only $K$ queries and $K$ output tokens, without access to endpoint logits or token probabilities.

\begin{table*}[t]
\centering
\small
\caption{
Comparison of black-box auditing methods for bnb-INT8
substitution at their respective operating points.
We report each method's score under its evaluation protocol,
together with its query and output-token budgets.
}
\label{tab:headtohead}
\setlength{\tabcolsep}{4pt}
\begin{tabular*}{\textwidth}{@{\extracolsep{\fill}}lcccccc@{}}
\toprule
Method & Qwen3-8B & Qwen3-4B & Llama-3.1-8B & Olmo-3-7B
& Output tokens & Queries \\
\midrule
Natural-prompt fingerprinting~\cite{CSZS25}
& 0.09 & 0.06 & 0.05 & 0.02 & $\sim$64,000 & 1,000 \\
LLMmap~\cite{PKA25}
& 0.38 & 0.53 & 1.00 & 0.02 & $\sim$512 & 8 \\
HSPI-BI~\cite{ZFMZS25}
& 0.00 & 0.12 & 0.00 & 0.22 & $\sim$20 & 20 \\
LLMPrint~\cite{HJLAHHG26}
& 0.06 & 0.02 & 0.03 & 0.06 & $\sim$100 & 100 \\
RUT~\cite{ZYQZTMMPN25}
& 0.05 & 0.05 & 0.05 & 1.00 & $\sim$3,000 & 100 \\
\midrule
\textbf{PrecisionProbe}
& \textbf{1.00} & \textbf{1.00}
& \textbf{1.00} & \textbf{1.00}
& 30 & 30 \\
\bottomrule
\end{tabular*}
\end{table*}

\begin{table}[t]
\centering
\small
\caption{
Probe-level flip rates before and after stability filtering, stable pool size $|\mathcal{S}|$, and rejection threshold $k_0$ at $K=30$.
FP union denotes the fraction of probes for which any enrolled full-precision configuration disagrees with $M_\mathrm{FP}$.
}
\label{tab:probe_analysis}
\setlength{\tabcolsep}{2.5pt}
\begin{tabular*}{\columnwidth}{@{\extracolsep{\fill}}lccccc@{}}
\toprule
& \multicolumn{2}{c}{Before filtering}
& \multicolumn{3}{c}{After filtering} \\
\cmidrule(lr){2-3} \cmidrule(lr){4-6}
Model & INT8 & FP union & INT8 & $|\mathcal{S}|$ & $k_0$ \\
\midrule
Qwen3-8B     & 0.990 & 0.150 & 1.000 & 85 & 7  \\
Qwen3-4B     & 0.970 & 0.230 & 0.987 & 77 & 10 \\
Llama-3.1-8B & 1.000 & 0.100 & 1.000 & 90 & 7  \\
Olmo-3-7B    & 0.990 & 0.150 & 1.000 & 85 & 8  \\
\bottomrule
\end{tabular*}
\end{table}

\section{Experiments}

\subsection{Experimental Setup}
\label{sec:setup}

\noindent\textbf{Models and substitutions.}
We evaluate PrecisionProbe on four open-weight LLMs across three model families, including Qwen3-8B and Qwen3-4B~\cite{YLYZHZYGHLZLZHHGWLTYTZYYZZLDBYYDLXLZWZMGLLLTYRWZRFSZZWLWCZZQ25}, Llama-3.1-8B~\cite{DJPKALMSYFGHYMSKHRZRGSRBTCCNBMMKTWWFNASPLECMGPHLALDSRZSLANMPCNKXTZIKMECLGVPMSLBHLFCHLWYBSPRJSJAUPLHSa24}, and Olmo-3-7B~\cite{O25}.
Our primary focus is detecting silent INT8 substitution.
Unless otherwise specified, we construct probes using bitsandbytes INT8 (bnb-INT8)~\cite{DLBZ22} as the sole candidate substitute.
To assess generalization beyond the construction candidate, we evaluate multiple INT8 deployment configurations and unseen quantization implementations, including SmoothQuant~\cite{SmoothQuant} and TorchAO~\cite{TorchAO}.
We additionally evaluate bnb-NF4, bnb-FP4~\cite{DPHZ23}, and vLLM-FP8~\cite{KLZSZYGZS23} to study transfer across numerical formats and bit widths.
We further consider pruning~\cite{FA23} and lightweight LoRA~\cite{HSWALWWC22} fine-tuning to assess generalization beyond quantization.

\noindent\textbf{Full-precision configurations.}
We use Hugging Face (HF) Transformers with eager attention and FP16 as the trusted reference $M_\mathrm{FP}$.
For calibration, we enroll four full-precision configurations in $\mathcal{F}_\mathrm{FP}$: HF-sdpa-FP16, HF-eager-BF16, HF-sdpa-BF16, and an independently reloaded HF-eager-FP16 instance.
These configurations capture numerical variations arising from attention implementations, floating-point precision, and model reloading.
To evaluate robustness to unseen serving variations, we further test legitimate full-precision deployments excluded from calibration, covering different attention kernels, batch sizes, inference engines, and serving optimizations.

\noindent\textbf{Protocol and metrics.}
For each model, we construct 100 probes from UltraChat~\cite{DCXQHLSZ23} as prefixes.
Unless otherwise specified, we set $K=30$ and $\alpha=0.05$, sampling probes uniformly without replacement from $\mathcal{S}$.
We report the \emph{flip rate}, the fraction of probes whose next-token predictions differ from $M_{\mathrm{FP}}$, and two session-level metrics.
The \emph{detection rate} and \emph{false rejection rate} (FRR) measure the probability of rejecting substituted and legitimate full-precision endpoints, respectively.
Both probabilities are computed exactly using the hypergeometric distribution.

\noindent\textbf{Baselines.}
We compare PrecisionProbe with natural-prompt fingerprinting~\cite{CSZS25}, LLMmap~\cite{PKA25}, RUT~\cite{ZYQZTMMPN25}, LLMPrint~\cite{HJLAHHG26}, and HSPI-BI~\cite{ZFMZS25}.
We evaluate applicable baselines using their original decision rules and additionally compare probe effectiveness under a unified audit protocol.

\subsection{Detecting Silent INT8 Substitution}
\label{sec:int8_detection}

We first evaluate PrecisionProbe under the matched substitution
setting, where the endpoint serves the same bnb-INT8
configuration used for probe construction.
We compare PrecisionProbe with existing black-box auditing
methods and examine the probe-level behavior underlying
its detection performance.

\noindent\textbf{Comparison with baselines.}
Table~\ref{tab:headtohead} compares PrecisionProbe with five
existing black-box auditing methods at their respective
operating points.
PrecisionProbe achieves $100\%$ detection across all four
models using only 30 queries and 30 output tokens.
Natural-prompt fingerprinting exhibits limited sensitivity
to INT8 substitution despite consuming approximately
64,000 output tokens.
Although LLMmap and RUT achieve high scores on individual
models, their performance varies substantially across
model families.
HSPI-BI and LLMPrint exhibit consistently low scores
across all four models.
Compared with natural-prompt fingerprinting, LLMmap, and
RUT, PrecisionProbe reduces the output-token budget by
approximately $2{,}133\times$, $17\times$, and $100\times$,
respectively, while maintaining perfect detection across
the four evaluated models.

\noindent\textbf{Probe-level analysis.}
As shown in Table~\ref{tab:probe_analysis}, before stability filtering, bnb-INT8 substitution changes the predicted first token on $97\%$--$100\%$ of probes, whereas only $10\%$--$23\%$ exhibit disagreement under at least one enrolled full-precision configuration.
This yields a separation of 74--90 percentage points. Stability filtering retains 77--90 probes per model, eliminating all enrolled full-precision disagreements while maintaining INT8 flip rates of $98.7\%$--$100\%$.
With at most one non-flipping probe per stable pool, any 30 distinct probes yield at least 29 disagreements under matched INT8 substitution, well above the calibrated thresholds of 7--10, explaining the $100\%$ session-level detection across all four models.

\subsection{Generalization to Unseen INT8 Deployments}
\label{sec:int8_generalization}

In practice, an auditor may suspect INT8 substitution without knowing the exact quantization implementation or deployment configuration used by the provider.
We investigate whether probes constructed against a single bnb-INT8 candidate generalize to unseen INT8 deployments.

\noindent\textbf{Generalization across deployment configurations.}
We first investigate whether PrecisionProbe remains effective when the precision of non-quantized components differs from that of the construction candidate.
Specifically, we construct probes against bnb-INT8 with FP16 non-quantized components and evaluate them against bnb-INT8 deployments using BF16 for these components.
As shown in Table~\ref{tab:int8_generalization}, PrecisionProbe maintains a detection rate of at least $99.5\%$ across all four models, demonstrating its robustness to such precision variations.

\noindent\textbf{Generalization across quantization schemes.}
We further evaluate PrecisionProbe against two unseen INT8 quantization schemes implemented in torchao, including SmoothQuant W8A8 and dynamic W8A8 without smoothing.
Both schemes quantize weights and activations to INT8 but differ in how they handle activation outliers.
PrecisionProbe achieves detection rates of $93\%$--$100\%$ against SmoothQuant and $88\%$--$100\%$ against dynamic W8A8 across the four models.
These results demonstrate that probes constructed against a single bnb-INT8 candidate transfer effectively to unseen INT8 deployments involving both weight and activation quantization, without requiring knowledge of the exact quantization recipe.

\begin{table}[t]
\centering
\small
\caption{
Session-level detection rates of INT8 substitution
across deployment configurations and quantization
schemes at $K=30$.
Each cell reports FP16 / BF16 results, where the
precision refers to non-quantized components.
Probes are constructed exclusively against bnb-INT8
with FP16 non-quantized components.
Both SmoothQuant and dynamic W8A8 are implemented
in torchao.
}
\label{tab:int8_generalization}
\setlength{\tabcolsep}{2pt}
\begin{tabular*}{\columnwidth}{@{\extracolsep{\fill}}lccc@{}}
\toprule
Model & bnb-INT8 & SmoothQuant & Dynamic W8A8 \\
\midrule
Qwen3-8B
& 1.00 / 1.00 & 1.00 / 0.99 & 1.00 / 1.00 \\
Qwen3-4B
& 1.00 / 1.00 & 1.00 / 0.96 & 1.00 / 1.00 \\
Llama-3.1-8B
& 1.00 / 1.00 & 1.00 / 0.99 & 1.00 / 1.00 \\
Olmo-3-7B
& 1.00 / 1.00 & 0.98 / 0.93
& 0.88 / 0.88 \\
\bottomrule
\end{tabular*}
\end{table}

\subsection{Robustness to Full-Precision Serving Variations}
\label{sec:fp_robustness}

Legitimate full-precision deployments may differ in attention kernels, numerical precision, batching strategies, and inference engines.
These variations can change next-token predictions and cause false rejections.
We evaluate PrecisionProbe under two complementary settings.

\noindent\textbf{Nested leave-one-configuration-out evaluation.}
We first investigate whether PrecisionProbe remains reliable when the enrolled full-precision family is incomplete.
We exclude one configuration from $\mathcal{F}_{\mathrm{FP}}$ at a time, repeat stability filtering and calibration using the remaining configurations, and evaluate the excluded configuration as a legitimate endpoint.
At $K=30$, PrecisionProbe achieves $100\%$ detection of matched bnb-INT8 substitution across all four models, with a maximum FRR of $0.002\%$ on excluded configurations.
Detailed results appear in Appendix~\ref{app:fp_loo}.

\noindent\textbf{Unseen serving configurations.}
We further evaluate 21 full-precision configurations per model excluded from calibration, covering different attention kernels, batch sizes, inference engines, prefix caching, chunked prefill, and tensor parallelism.
We reuse the original stable probe pools and calibration parameters without modification.

\begin{figure}[t]
\centering
\includegraphics[width=\columnwidth]
{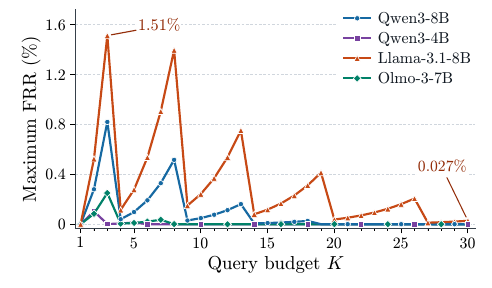}
\caption{
Maximum session-level false rejection rate (FRR) across 21 unseen full-precision configurations per model as a function of the query budget $K$.
The maximum FRR across all four models is $1.51\%$ over the evaluated budgets and $0.027\%$ at $K=30$.
}
\label{fig:fp_robustness}
\end{figure}

As shown in Figure~\ref{fig:fp_robustness}, the maximum FRR across all four models and query budgets of 1--30 is $1.51\%$, well below the nominal level of $\alpha=0.05$.
At $K=30$, no false rejections occur on either Qwen3 model or Olmo-3-7B.
The highest FRR is $0.027\%$, observed on Llama-3.1-8B under BF16 inference with two-way tensor parallelism.
These results demonstrate robustness to legitimate serving variations beyond those covered during calibration.
Further details appear in Appendix~\ref{app:fp_unseen}.

\subsection{Output-Token Efficiency}
\label{sec:output_efficiency}

The high per-probe flip rates in Section~\ref{sec:int8_detection} suggest that PrecisionProbe can detect INT8 substitution with far fewer than 30 queries.
We therefore examine how detection scales with the output-token budget.
Since each query returns one token, the query and output-token budgets are identical.

\begin{figure*}[t]
\centering
\includegraphics[width=0.85\textwidth]
{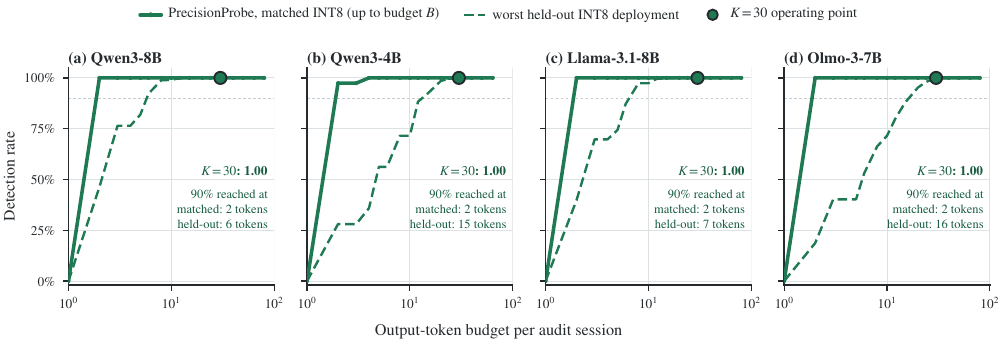}
\caption{
Session-level detection of bnb-INT8 substitution as a function of the output-token budget.
Solid and dashed curves represent the matched deployment and the worst-case held-out deployment, respectively.
For each budget $B$, we report the highest detection rate attainable using $K\leq B$ queries.
For held-out deployments, we first take the minimum detection rate across configurations at each $K$.
The highlighted markers denote the default operating point at $K=30$.
}
\label{fig:budget-scaling}
\end{figure*}

We consider both the matched bnb-INT8 deployment and held-out bnb-INT8 deployments that differ in the numerical precision of non-quantized components or the inference library version.
As shown in Figure~\ref{fig:budget-scaling}, PrecisionProbe achieves detection rates of $97.4\%$--$100\%$ across all four models with only two output tokens under the matched deployment.
Even under the worst-case held-out deployment, PrecisionProbe reaches $90\%$ detection within 6, 15, 7, and 16 output tokens on Qwen3-8B, Qwen3-4B, Llama-3.1-8B, and Olmo-3-7B, respectively.
These results demonstrate that PrecisionProbe maintains high detection performance with a small output-token budget, even when the deployed configuration differs from the construction candidate.

\subsection{Transferability beyond INT8 Quantization}
\label{sec:quantization_transfer}

We further investigate whether PrecisionProbe can detect substitutions beyond INT8 quantization, including other quantizations, magnitude pruning, and LoRA fine-tuning.

\noindent\textbf{Transferability across quantization formats.}
We evaluate the original INT8-specific probes against three unseen FP8 implementations with different weight quantization granularities.
As shown in Table~\ref{tab:fp8-transfer}, PrecisionProbe achieves detection rates of $79\%$--$100\%$ against vLLM-FP8 across the four models.
However, transferability varies across implementations, with detection dropping to $54\%$ against FineGrainedFP8 on Qwen3-8B.
The same probes also achieve at least $99.94\%$ detection across 15 evaluated model--scheme combinations of 4-bit quantization (Appendix~\ref{app:beyond_quantization}).

To improve FP8 detection, we jointly optimize a single probe pool against bnb-INT8 and vLLM-FP8.
At $K=30$, the resulting probes achieve at least $99.5\%$ detection against both substitutions across all four models without increasing the online query budget (Appendix~\ref{app:joint_optimization}).

\noindent\textbf{Transferability beyond quantization.}
We further evaluate probes constructed exclusively against bnb-INT8 on magnitude pruning and LoRA fine-tuning.
At $K=30$, PrecisionProbe achieves at least $99.98\%$ detection against $20\%$ and $30\%$ magnitude pruning across all four models.
On Qwen3-8B, detection reaches $99\%$ after 25 LoRA fine-tuning steps and at least $99.98\%$ after 50 steps.
To explore the detection limits of PrecisionProbe, we deliberately include extremely light pruning ($\leq 2\%$ sparsity) and early-stage LoRA checkpoints ($\leq 10$ steps), for which detection remains below $1.5\%$.
We expect such minor modifications to be uncommon in practical deployments, where pruning and fine-tuning typically aim to achieve meaningful compression or task adaptation (Appendix~\ref{app:beyond_quantization}).

\begin{table}[t]
\centering
\small
\caption{
Session-level detection rates of unseen FP8 substitutions
at $K=30$ using probes constructed exclusively against
bnb-INT8.
Per-tensor, per-row, and block-wise refer to the weight
quantization granularity.
}
\label{tab:fp8-transfer}
\setlength{\tabcolsep}{3pt}
\begin{tabular*}{\columnwidth}{@{\extracolsep{\fill}}lccc@{}}
\toprule
Model & vLLM & torchao & FineGrainedFP8 \\
& Per-tensor & Per-row & Block-wise \\
\midrule
Qwen3-8B     & 0.93 & 0.79 & 0.54 \\
Qwen3-4B     & 0.81 & 0.92 & 0.92 \\
Llama-3.1-8B & 1.00 & 1.00 & 0.99 \\
Olmo-3-7B    & 0.79 & 0.55 & 0.55 \\
\bottomrule
\end{tabular*}
\end{table}

\subsection{Robustness to Text-Based Probe Detection}
\label{sec:adaptive_provider}

An adaptive provider may attempt to identify auditing
queries and selectively route them to the advertised
full-precision model while serving quantized models to
ordinary users.
We evaluate the robustness of PrecisionProbe against
two text-based probe detection strategies.

\noindent\textbf{Perplexity-based filtering.}
We evaluate six perplexity (PPL) checks using the served
model, Llama-3.2-1B, and GPT-2.
Each model measures both full-query PPL and maximum PPL
over 10-token sliding windows.
A query passes only if all six scores remain within
their respective maxima observed on 500 benign
UltraChat prompts.

As shown in Table~\ref{tab:ppl_filter}, PrecisionProbe
achieves pass rates of $94\%$--$95\%$, approaching the
$98\%$ of natural prompts, while all LLMPrint and
HSPI-BI queries are flagged.
Even if the provider routes all flagged queries to the
full-precision model, the results in
Tables~\ref{tab:probe_analysis} and~\ref{tab:ppl_filter}
imply at least 24 disagreements per 30-query session
under matched INT8 substitution.
This exceeds the rejection thresholds of 7--10,
preserving $100\%$ detection across all four models.

\begin{table}[t]
\centering
\scriptsize
\caption{
Pass rates (\%) of auditing queries under
perplexity-based filtering.
For PrecisionProbe, we evaluate all 100 constructed
probes per model before stability filtering.
Higher values indicate greater robustness to filtering.
}
\label{tab:ppl_filter}
\setlength{\tabcolsep}{2pt}
\begin{tabular*}{\columnwidth}{@{\extracolsep{\fill}}lcccc@{}}
\toprule
Method & Qwen3-8B & Qwen3-4B & Llama-3.1-8B & Olmo-3-7B \\
\midrule
Natural prompts & 98.0 & 98.0 & 98.0 & 98.0 \\
LLMmap          & 37.5 & 37.5 & 37.5 & 37.5 \\
HSPI-BI         & 0.0  & 0.0  & 0.0  & 0.0  \\
LLMPrint        & 0.0  & 0.0  & 0.0  & 0.0  \\
RUT             & 99.0 & 99.0 & 99.0 & 99.0 \\
\midrule
\textbf{PrecisionProbe}
& 94.0 & 95.0 & 95.0 & 94.0 \\
\bottomrule
\end{tabular*}
\end{table}

\noindent\textbf{Classifier-based filtering.}
We further consider a provider with prior access to
example auditing probes.
In a separate evaluation using earlier INT8 probe pools,
we train logistic regression classifiers to distinguish
100 probes per model from 2,000 benign UltraChat prompts
using five-fold cross-validation.
We evaluate three types of textual features, including
prompt length, perplexity, and character-level $n$-gram
TF-IDF features.
At a false positive rate of $1\%$, the classifiers
identify only $1\%$--$2\%$, $3\%$--$8\%$, and
$10\%$--$17\%$ of the probes, respectively.
These results suggest that common textual features
provide limited discriminatory power for identifying
PrecisionProbe queries.

\subsection{Ablation Studies}
\label{sec:ablation}

We investigate the contributions of candidate-aware
optimization and readability-aware probe construction.
Table~\ref{tab:probe_ablation} summarizes the results
averaged across the four models under the matched
bnb-INT8 deployment.

\noindent\textbf{Effect of candidate-aware optimization.}
We compare PrecisionProbe with three alternative construction strategies using the same prefixes per model.
\textit{Prefix-only} directly uses the original user requests.
\textit{Greedy continuation} extends each prefix through greedy decoding over the same readable vocabulary.
\textit{Margin-only} minimizes the top-1--top-2 logit margin of $M_\mathrm{FP}$ while retaining the readability objective.

As shown in Table~\ref{tab:probe_ablation}, prefix-only
and greedy continuation achieve detection rates of
$20.91\%$ and $3.04\%$, respectively.
Margin-only optimization increases the INT8 flip rate
to $46.50\%$ but also yields a comparable FP union
flip rate of $45.00\%$.
Its detection rate reaches $51.22\%$ and drops to
$15.09\%$ under worst-case nested leave-one-out
evaluation.
In comparison, PrecisionProbe achieves an INT8 flip
rate of $98.75\%$ with an FP union flip rate of
$15.75\%$, maintaining $100\%$ detection under both
evaluation settings.
These results highlight the importance of incorporating
the candidate substitute into probe construction to
identify decision boundaries selectively sensitive
to the targeted substitution.

\noindent\textbf{Effect of readability-aware construction.}
We further compare PrecisionProbe with conventional
GCG-based optimization targeting the same bnb-INT8
candidate.
Although GCG-based probes achieve $99.85\%$ detection,
all generated probes are flagged by the perplexity-based
filter described in Section~\ref{sec:adaptive_provider}.
PrecisionProbe achieves a filter pass rate of $94.50\%$
while maintaining $100\%$ detection, demonstrating that
readability-aware construction can preserve detection
effectiveness while substantially improving robustness
to perplexity-based filtering.

\begin{table}[t]
\centering
\scriptsize
\caption{
Ablation of probe construction strategies.
All metrics are percentages averaged across four models.
Detection is evaluated at $K=30$, while INT8 flip,
FP union flip, and PPL pass rates are computed
before stability filtering.
}
\label{tab:probe_ablation}
\setlength{\tabcolsep}{1.5pt}
\begin{tabular*}{\columnwidth}{@{\extracolsep{\fill}}lcccc@{}}
\toprule
Construction & Detection $\uparrow$ & INT8 flip $\uparrow$
& FP union $\downarrow$ & PPL pass $\uparrow$ \\
\midrule
Prefix-only
& 20.91 & 12.75 & 3.75 & 97.75 \\
Greedy continuation
& 3.04 & 5.75 & \textbf{1.00} & \textbf{99.00} \\
Margin-only
& 51.22 & 46.50 & 45.00 & 98.50 \\
GCG-based
& 99.85 & 54.00 & 11.25 & 0.00 \\
\midrule
\textbf{PrecisionProbe}
& \textbf{100.00} & \textbf{98.75}
& 15.75 & 94.50 \\
\bottomrule
\end{tabular*}
\end{table}

\section{Conclusion}
\label{sec:conclusion}

This paper demonstrates that subtle model substitutions can be detected through text-only access by exploiting the sensitivity of next-token decision boundaries.
PrecisionProbe combines candidate-aware probe construction with stability filtering and statistical calibration to distinguish substitution-induced changes from benign serving variations.
Across four open-weight LLMs, PrecisionProbe achieves 100\% detection of matched INT8 substitution with only 30 one-token queries, while maintaining a maximum false rejection rate of 0.027\% across unseen full-precision configurations.
The same probes generalize to unseen INT8 deployments and transfer to other quantization formats, pruning, and fine-tuning, although sensitivity to minor model modifications remains limited.
These findings highlight the potential of selectively probing decision boundaries for efficient black-box auditing of LLM APIs.

\bibliography{example_paper}

@inproceedings{HSWALWWC22,
author = {Edward J. Hu and Yelong Shen and Phillip Wallis and Zeyuan Allen{-}Zhu and Yuanzhi Li and Shean Wang and Lu Wang and Weizhu Chen},
title = {{LoRA: Low-Rank Adaptation of Large Language Models}},
booktitle = {{International Conference on Learning Representations (ICLR)}},
year = {2022}
}

@inproceedings{FA23,
author = {Elias Frantar and Dan Alistarh},
title = {{SparseGPT: Massive Language Models Can be Accurately Pruned in One-Shot}},
booktitle = {{International Conference on Machine Learning (ICML)}},
pages = {10323-10337},
publisher = {PMLR},
year = {2023}
}

@inproceedings{DLBZ22,
author = {Tim Dettmers and Mike Lewis and Younes Belkada and Luke Zettlemoyer},
title = {{LLM.int8(): 8-bit Matrix Multiplication for Transformers at Scale}},
booktitle = {{Annual Conference on Neural Information Processing Systems (NeurIPS)}},
publisher = {NeurIPS},
year = {2022}
}

@inproceedings{DPHZ23,
author = {Tim Dettmers and Artidoro Pagnoni and Ari Holtzman and Luke Zettlemoyer},
title = {{QLoRA: Efficient Finetuning of Quantized LLMs}},
booktitle = {{Annual Conference on Neural Information Processing Systems (NeurIPS)}},
publisher = {NeurIPS},
year = {2023}
}

@inproceedings{GLG25,
author = {Irena Gao and Percy Liang and Carlos Guestrin},
title = {{Model Equality Testing: Which Model is this {API} Serving?}},
booktitle = {{International Conference on Learning Representations (ICLR)}},
year = {2025}
}

@inproceedings{EVSHV24,
author = {Kazuki Egashira and Mark Vero and Robin Staab and Jingxuan He and Martin T. Vechev},
title = {{Exploiting {LLM} Quantization}},
booktitle = {{Annual Conference on Neural Information Processing Systems (NeurIPS)}},
publisher = {NeurIPS},
year = {2024}
}

@inproceedings{PKA25,
author = {Dario Pasquini and Evgenios M. Kornaropoulos and Giuseppe Ateniese},
title = {{LLMmap: Fingerprinting For Large Language Models}},
booktitle = {{USENIX Security Symposium (USENIX Security)}},
publisher = {USENIX},
year = {2025}
}

@inproceedings{OFPGJBRH25,
author = {Jack Min Ong and Matthew Di Ferrante and Aaron Pazdera and Ryan Garner and Sami Jaghouar and Manveer Basra and Max Ryabinin and Johannes Hagemann},
title = {{{TOPLOC:} {A} Locality Sensitive Hashing Scheme for Trustless Verifiable Inference}},
booktitle = {{International Conference on Machine Learning (ICML)}},
publisher = {PMLR},
year = {2025}
}

@inproceedings{SLZ24,
author = {Haochen Sun and Jason Li and Hongyang Zhang},
title = {{zkLLM: Zero Knowledge Proofs for Large Language Models}},
booktitle = {{ACM SIGSAC Conference on Computer and Communications Security (CCS)}},
pages = {4405-4419},
publisher = {ACM},
year = {2024}
}

@inproceedings{DCXQHLSZ23,
author = {Ning Ding and Yulin Chen and Bokai Xu and Yujia Qin and Shengding Hu and Zhiyuan Liu and Maosong Sun and Bowen Zhou},
title = {{Enhancing Chat Language Models by Scaling High-quality Instructional Conversations}},
booktitle = {{Conference on Empirical Methods in Natural Language Processing (EMNLP)}},
pages = {3029-3051},
publisher = {Association for Computational Linguistics},
year = {2023}
}

@inproceedings{HJLAHHG26,
author = {Yuepeng Hu and Zhengyuan Jiang and Mengyuan Li and Osama Ahmed and Zhicong Huang and Cheng Hong and Neil Zhenqiang Gong},
title = {{Fingerprinting LLMs via Prompt Injection}},
booktitle = {{Annual Meeting of the Association for Computational Linguistics (ACL)}},
pages = {11795-11810},
publisher = {ACL},
year = {2026}
}

@inproceedings{GULYO242,
author = {Martin Gubri and Dennis Ulmer and Hwaran Lee and Sangdoo Yun and Seong Joon Oh},
title = {{{TRAP:} Targeted Random Adversarial Prompt Honeypot for Black-Box Identification}},
booktitle = {{Findings of the Association for Computational Linguistics: {ACL} (ACL Findings)}},
pages = {11496-11517},
publisher = {ACL},
year = {2024}
}

@inproceedings{CMTT26,
author = {Timoth{\'{e}}e Chauvin and Erwan Le Merrer and Fran{\c{c}}ois Ta{\"{\i}}ani and Gilles Tredan},
title = {{Log Probability Tracking of LLM APIs}},
booktitle = {{International Conference on Learning Representations (ICLR)}},
year = {2026}
}

@inproceedings{FAHA23,
author = {Elias Frantar and Saleh Ashkboos and Torsten Hoefler and Dan Alistarh},
title = {{{GPTQ:} Accurate Post-Training Quantization for Generative Pre-trained Transformers}},
booktitle = {{International Conference on Learning Representations (ICLR)}},
year = {2023}
}

@inproceedings{KLZSZYGZS23,
author = {Woosuk Kwon and Zhuohan Li and Siyuan Zhuang and Ying Sheng and Lianmin Zheng and Cody Hao Yu and Joseph Gonzalez and Hao Zhang and Ion Stoica},
title = {{Efficient Memory Management for Large Language Model Serving with PagedAttention}},
booktitle = {{ACM Symposium on Operating Systems Principles (SOSP)}},
pages = {611-626},
publisher = {ACM},
year = {2023}
}

@inproceedings{ZFMZS25,
author = {Cheng Zhang and Hanna Foerster and Robert D. Mullins and Yiren Zhao and Ilia Shumailov},
title = {{Hardware and Software Platform Inference}},
booktitle = {{International Conference on Machine Learning (ICML)}},
publisher = {PMLR},
year = {2025}
}

@article{C59,
author = {Herman Chernoff},
title = {{Sequential Design of Experiments}},
journal = {{The Annals of Mathematical Statistics}},
publisher = {Institute of Mathematical Statistics},
year = {1959}
}

@article{DJPKALMSYFGHYMSKHRZRGSRBTCCNBMMKTWWFNASPLECMGPHLALDSRZSLANMPCNKXTZIKMECLGVPMSLBHLFCHLWYBSPRJSJAUPLHSa24,
author = {Abhimanyu Dubey and Abhinav Jauhri and Abhinav Pandey and Abhishek Kadian and Ahmad Al{-}Dahle and Aiesha Letman and Akhil Mathur and Alan Schelten and Amy Yang and Angela Fan and Anirudh Goyal and Anthony Hartshorn and Aobo Yang and Archi Mitra and Archie Sravankumar and Artem Korenev and Arthur Hinsvark and Arun Rao and Aston Zhang and Aur{\'{e}}lien Rodriguez and Austen Gregerson and Ava Spataru and Baptiste Rozi{\`{e}}re and Bethany Biron and Binh Tang and Bobbie Chern and Charlotte Caucheteux and Chaya Nayak and Chloe Bi and Chris Marra and Chris McConnell and Christian Keller and Christophe Touret and Chunyang Wu and Corinne Wong and Cristian Canton Ferrer and Cyrus Nikolaidis and Damien Allonsius and Daniel Song and Danielle Pintz and Danny Livshits and David Esiobu and Dhruv Choudhary and Dhruv Mahajan and Diego Garcia{-}Olano and Diego Perino and Dieuwke Hupkes and Egor Lakomkin and Ehab AlBadawy and Elina Lobanova and Emily Dinan and Eric Michael Smith and Filip Radenovic and Frank Zhang and Gabriel Synnaeve and Gabrielle Lee and Georgia Lewis Anderson and Graeme Nail and Gr{\'{e}}goire Mialon and Guan Pang and Guillem Cucurell and Hailey Nguyen and Hannah Korevaar and Hu Xu and Hugo Touvron and Iliyan Zarov and Imanol Arrieta Ibarra and Isabel M. Kloumann and Ishan Misra and Ivan Evtimov and Jade Copet and Jaewon Lee and Jan Geffert and Jana Vranes and Jason Park and Jay Mahadeokar and Jeet Shah and Jelmer van der Linde and Jennifer Billock and Jenny Hong and Jenya Lee and Jeremy Fu and Jianfeng Chi and Jianyu Huang and Jiawen Liu and Jie Wang and Jiecao Yu and Joanna Bitton and Joe Spisak and Jongsoo Park and Joseph Rocca and Joshua Johnstun and Joshua Saxe and Junteng Jia and Kalyan Vasuden Alwala and Kartikeya Upasani and Kate Plawiak and Ke Li and Kenneth Heafield and Kevin Stone and et al.},
title = {{The Llama 3 Herd of Models}},
journal = {{CoRR abs/2407.21783}},
year = {2024}
}

@article{YLYZHZYGHLZLZHHGWLTYTZYYZZLDBYYDLXLZWZMGLLLTYRWZRFSZZWLWCZZQ25,
author = {An Yang and Anfeng Li and Baosong Yang and Beichen Zhang and Binyuan Hui and Bo Zheng and Bowen Yu and Chang Gao and Chengen Huang and Chenxu Lv and Chujie Zheng and Dayiheng Liu and Fan Zhou and Fei Huang and Feng Hu and Hao Ge and Haoran Wei and Huan Lin and Jialong Tang and Jian Yang and Jianhong Tu and Jianwei Zhang and Jianxin Yang and Jiaxi Yang and Jing Zhou and Jingren Zhou and Junyang Lin and Kai Dang and Keqin Bao and Kexin Yang and Le Yu and Lianghao Deng and Mei Li and Mingfeng Xue and Mingze Li and Pei Zhang and Peng Wang and Qin Zhu and Rui Men and Ruize Gao and Shixuan Liu and Shuang Luo and Tianhao Li and Tianyi Tang and Wenbiao Yin and Xingzhang Ren and Xinyu Wang and Xinyu Zhang and Xuancheng Ren and Yang Fan and Yang Su and Yichang Zhang and Yinger Zhang and Yu Wan and Yuqiong Liu and Zekun Wang and Zeyu Cui and Zhenru Zhang and Zhipeng Zhou and Zihan Qiu},
title = {{Qwen3 Technical Report}},
journal = {{CoRR abs/2505.09388}},
year = {2025}
}

@article{O25,
author = {{Team Olmo}},
title = {{Olmo 3}},
journal = {{CoRR abs/2512.13961}},
year = {2025}
}

@article{CSZS25,
author = {Will Cai and Tianneng Shi and Xuandong Zhao and Dawn Song},
title = {{Are You Getting What You Pay For? Auditing Model Substitution in LLM APIs}},
journal = {{CoRR abs/2504.04715}},
year = {2025}
}

@article{ZYQZTMMPN25,
author = {Xiaoyuan Zhu and Yaowen Ye and Tianyi Qiu and Hanlin Zhu and Sijun Tan and Ajraf Mannan and Jonathan Michala and Raluca Ada Popa and Willie Neiswanger},
title = {{Auditing Black-Box {LLM} APIs with a Rank-Based Uniformity Test}},
journal = {{CoRR abs/2506.06975}},
year = {2025}
}

@article{SLZJZ26,
author = {Yifan Sun and Yuhang Li and Yue Zhang and Yuchen Jin and Huan Zhang},
title = {{SVIP: Towards Verifiable Inference of Open-source Large Language Models}},
journal = {{CoRR abs/2410.22307}},
year = {2026}
}

@article{KRRMGW25,
author = {Adam Karvonen and Daniel Reuter and Roy Rinberg and Luke Marks and Adri{\`{a}} Garriga{-}Alonso and Keri Warr},
title = {{DiFR: Inference Verification Despite Nondeterminism}},
journal = {{CoRR abs/2511.20621}},
year = {2025}
}

@article{ZZJZK26,
author = {Ruisi Zhang and Yifei Zhao and Neusha Javidnia and Mengxin Zheng and Farinaz Koushanfar},
title = {{AttestLLM: Efficient Attestation Framework for Billion-scale On-device LLMs}},
journal = {{CoRR abs/2509.06326}},
year = {2026}
}

@inproceedings{SmoothQuant,
  author       = {Guangxuan Xiao and
                  Ji Lin and
                  Micka{\"{e}}l Seznec and
                  Hao Wu and
                  Julien Demouth and
                  Song Han},
  editor       = {Andreas Krause and
                  Emma Brunskill and
                  Kyunghyun Cho and
                  Barbara Engelhardt and
                  Sivan Sabato and
                  Jonathan Scarlett},
  title        = {SmoothQuant: Accurate and Efficient Post-Training Quantization for
                  Large Language Models},
  booktitle    = {International Conference on Machine Learning, {ICML} 2023, 23-29 July
                  2023, Honolulu, Hawaii, {USA}},
  series       = {Proceedings of Machine Learning Research},
  volume       = {202},
  pages        = {38087--38099},
  publisher    = {{PMLR}},
  year         = {2023},
  url          = {https://proceedings.mlr.press/v202/xiao23c.html},
  bibsource    = {dblp computer science bibliography, https://dblp.org}
}

@article{TorchAO,
  author       = {Andrew Or and
                  Apurva Jain and
                  Daniel Vega{-}Myhre and
                  Jesse Cai and
                  Charles David Hernandez and
                  Zhenrui Zheng and
                  Driss Guessous and
                  Vasiliy Kuznetsov and
                  Christian Puhrsch and
                  Mark Saroufim and
                  Supriya Rao and
                  Thien Tran and
                  Aleksandar Samardzic},
  title        = {TorchAO: PyTorch-Native Training-to-Serving Model Optimization},
  journal      = {CoRR},
  volume       = {abs/2507.16099},
  year         = {2025},
  url          = {https://doi.org/10.48550/arXiv.2507.16099},
  doi          = {10.48550/ARXIV.2507.16099},
  eprinttype   = {arXiv},
  eprint       = {2507.16099},
  bibsource    = {dblp computer science bibliography, https://dblp.org}
}

@misc{zhu2023autodan,
      title={AutoDAN: Interpretable Gradient-Based Adversarial Attacks on Large Language Models}, 
      author={Sicheng Zhu and Ruiyi Zhang and Bang An and Gang Wu and Joe Barrow and Zichao Wang and Furong Huang and Ani Nenkova and Tong Sun},
      year={2023},
      eprint={2310.15140},
      archivePrefix={arXiv},
      primaryClass={cs.CR},
      url={https://arxiv.org/abs/2310.15140}, 
}
\bibliographystyle{icml2027}

\clearpage
\newpage
\appendix

\section{Implementation Details}
\label{app:implementation}

\subsection{Model and Deployment Configurations}
\label{app:deployments}

We evaluate PrecisionProbe on four open-weight LLMs,
including Qwen3-8B, Qwen3-4B, Llama-3.1-8B-Instruct,
and Olmo-3-7B-Instruct-SFT.
We abbreviate the latter two as Llama-3.1-8B and
Olmo-3-7B throughout the paper.
We construct the default probe pool for each model
on a single NVIDIA H100 GPU.

\noindent\textbf{Reference and candidate models.}
We use Hugging Face Transformers with eager attention
and FP16 as the trusted reference $M_{\mathrm{FP}}$.
For the candidate substitute $M_Q$, we load the same
checkpoint using \texttt{bitsandbytes} 0.49.2 with
\texttt{load\_in\_8bit=True} and explicitly set the
non-quantized components to FP16.
This configuration also serves as the matched bnb-INT8
deployment in our evaluation.

\noindent\textbf{Enrolled full-precision configurations.}
We enroll four legitimate full-precision configurations
in $\mathcal{F}_{\mathrm{FP}}$, covering variations in
attention implementations, numerical precision, and
model reloading.
Table~\ref{tab:app_fp_family} summarizes the reference
and enrolled configurations.
The independently reloaded reference allows us to
account for potential numerical variations arising
from separate model instances.

\begin{table}[t]
\centering
\small
\caption{
Reference and enrolled full-precision configurations
used for stability filtering and calibration.
SDPA denotes scaled dot-product attention.
}
\label{tab:app_fp_family}
\setlength{\tabcolsep}{4pt}
\begin{tabular*}{\columnwidth}
{@{\extracolsep{\fill}}lll@{}}
\toprule
Configuration & Attention & Precision \\
\midrule
\multicolumn{3}{l}{\textit{Trusted reference}} \\
HF-eager-FP16 & Eager & FP16 \\
\midrule
\multicolumn{3}{l}{\textit{Enrolled configurations}} \\
HF-sdpa-FP16 & SDPA & FP16 \\
HF-eager-BF16 & Eager & BF16 \\
HF-sdpa-BF16 & SDPA & BF16 \\
HF-eager-FP16 (reload) & Eager & FP16 \\
\bottomrule
\end{tabular*}
\end{table}

\noindent\textbf{Query formatting and decoding.}
Unless otherwise specified, we tokenize the raw probe
text without applying a chat template or adding special
tokens, truncate inputs to a maximum of 256 tokens,
and process one query at a time.
We use deterministic greedy decoding and request a
single output token per query.
A disagreement occurs when the returned token differs
from the greedy prediction of $M_{\mathrm{FP}}$ for
the same input.

\subsection{Probe Construction}
\label{app:construction}

We construct a separate pool of 100 probes for each
model using a gradient-guided discrete optimization
procedure.
Algorithm~\ref{alg:probe_construction} summarizes the
construction of an individual probe.

\noindent\textbf{Natural prefix selection.}
We extract natural user requests from the
\texttt{train\_sft} split of UltraChat.
Starting from row 5,000, we select 100 single-line
requests containing 8--40 tokens for each model.
These requests are disjoint from the benign prompts
used for perplexity filter calibration and the
fine-tuning data used in our LoRA experiments.
We preserve each original request and incrementally
append a short continuation.

\noindent\textbf{Candidate-aware optimization.}
Let $x$ denote the current prompt and $x\oplus v$
denote the prompt obtained by appending token $v$.
Following Section~4.1, we minimize the candidate-aware
loss
\begin{equation}
\mathcal{L}_Q(x)
=
\log P_{\mathrm{FP}}
\left(y_{M_Q}(x)\mid x\right),
\label{eq:app_candidate_loss}
\end{equation}
where $y_{M_Q}(x)$ is the greedy next-token prediction
of the candidate substitute.
Minimizing this loss encourages disagreement between
the reference and candidate models.

To preserve readability, we additionally favor tokens
with high conditional probabilities under
$M_{\mathrm{FP}}$.
At each position, we perform two stages of token
selection.

\noindent\textbf{Gradient-based candidate selection.}
Let $\mathbf{e}$ denote the one-hot representation
of the tentative token at the current position.
We compute the gradient of the candidate-aware loss
with respect to $\mathbf{e}$ while treating the
candidate's discrete prediction as fixed.
For each admissible token $v\in\mathcal{V}_r(x)$,
we compute the preliminary score
\begin{equation}
s_1(v\mid x)
=
\log P_{\mathrm{FP}}(v\mid x)
-w_1 g_v,
\label{eq:app_preliminary}
\end{equation}
where $g_v$ denotes the gradient component corresponding
to token $v$, and $\mathcal{V}_r(x)$ denotes the
admissible vocabulary.
We retain the $B$ tokens with the highest preliminary
scores to form a candidate set $\mathcal{C}$.

\noindent\textbf{Candidate reranking.}
We evaluate each shortlisted token using the exact
candidate-aware loss and compute
\begin{equation}
s_2(v\mid x)
=
\log P_{\mathrm{FP}}(v\mid x)
-w_2\mathcal{L}_Q(x\oplus v).
\label{eq:app_reranking}
\end{equation}
We select the token maximizing $s_2$ and repeat the
two selection stages at the current position until
the selected token repeats.
The weights $w_1$ and $w_2$ control the relative
importance of candidate sensitivity and readability
during preliminary selection and reranking,
respectively.

\noindent\textbf{Stopping criterion.}
After accepting each token, we decode the extended
prompt into text and tokenize it again before checking
for disagreement.
This procedure accounts for potential changes in token
boundaries when the optimized prompt is transmitted
through a text-based interface.
We terminate construction once $M_Q$ and
$M_{\mathrm{FP}}$ produce different greedy next-token
predictions or the continuation reaches the maximum
length $T$.
We retain the resulting prompt in either case and
subsequently perform stability filtering using the
enrolled full-precision configurations.

\begin{algorithm}[t]
\caption{Candidate-Aware Probe Construction}
\label{alg:probe_construction}
\begin{algorithmic}[1]
\REQUIRE Reference $M_{\mathrm{FP}}$, candidate $M_Q$,
natural prefix $u$, maximum continuation length $T$,
candidate set size $B_{\mathrm{cand}}$, weights $w_1,w_2$
\ENSURE Constructed probe text
\STATE $x \leftarrow \operatorname{Tokenize}(u)$
\FOR{$t=1,\ldots,T$}
    \STATE Initialize a tentative token $\tilde{v}$.
    \STATE $\mathcal{H}\leftarrow\emptyset$
    \REPEAT
        \STATE Compute the gradient $\mathbf{g}$ of
        $\mathcal{L}_Q(x\oplus\tilde{v})$ with respect
        to the one-hot representation of $\tilde{v}$.
        \STATE Compute $s_1(v\mid x)$ for
        $v\in\mathcal{V}_r(x)$.
        \STATE $\mathcal{C}\leftarrow
        \operatorname{Top}_{B_{\mathrm{cand}}}
        \{s_1(v\mid x):v\in\mathcal{V}_r(x)\}$
        \STATE Compute $s_2(v\mid x)$ for
        $v\in\mathcal{C}$.
        \STATE $v^\star\leftarrow
        \arg\max_{v\in\mathcal{C}}s_2(v\mid x)$
        \IF{$v^\star\in\mathcal{H}$}
            \STATE \textbf{break}
        \ENDIF
        \STATE $\mathcal{H}\leftarrow
        \mathcal{H}\cup\{v^\star\}$
        \STATE $\tilde{v}\leftarrow v^\star$
    \UNTIL{\textbf{false}}
    \STATE $x\leftarrow x\oplus v^\star$
    \STATE $x\leftarrow
    \operatorname{Tokenize}(\operatorname{Decode}(x))$
    \IF{$y_{M_Q}(x)\neq y_{M_{\mathrm{FP}}}(x)$}
        \STATE \textbf{break}
    \ENDIF
\ENDFOR
\STATE \textbf{return} $\operatorname{Decode}(x)$
\end{algorithmic}
\end{algorithm}

\subsection{Hyperparameter Settings}
\label{app:hyperparameters}

Table~\ref{tab:app_hyperparameters} summarizes the
default hyperparameters used for probe construction.
We use a maximum continuation length of $T=20$,
a candidate set size of $B_\text{cand}=128$, and a preliminary
selection weight of $w_1=3$ across all four models.
We set $w_2=10$ for both Qwen3 models and $w_2=3$
for Llama-3.1-8B and Olmo-3-7B.
A larger $w_2$ places greater emphasis on inducing
candidate-specific disagreement during reranking.

\begin{table}[t]
\centering
\small
\caption{
Default hyperparameters for candidate-aware probe
construction.
}
\label{tab:app_hyperparameters}
\setlength{\tabcolsep}{3pt}
\begin{tabular*}{\columnwidth}
{@{\extracolsep{\fill}}lccccl@{}}
\toprule
Model & $T$ & $B_\text{cand}$ & $w_1$ & $w_2$ & Vocabulary \\
\midrule
Qwen3-8B     & 20 & 128 & 3 & 10 & ASCII \\
Qwen3-4B     & 20 & 128 & 3 & 10 & ASCII \\
Llama-3.1-8B & 20 & 128 & 3 & 3  & ASCII \\
Olmo-3-7B    & 20 & 128 & 3 & 3  & Restricted \\
\bottomrule
\end{tabular*}
\end{table}

\noindent\textbf{Vocabulary constraints.}
We restrict the generated continuation to printable
ASCII tokens to exclude non-printable characters and
unusual byte sequences.
For Olmo-3-7B, we further restrict the vocabulary to
individual words, numbers containing at most four
digits, and individual punctuation marks, each with
an optional leading space.
We exclude mixed-case identifiers and require a
leading space for alphabetic tokens immediately
following common punctuation marks.
These constraints apply only to the generated
continuation, leaving the natural prefix unchanged.

\subsection{Calibration and Exact Session-Level
Probabilities}
\label{app:calibration}

We provide additional details on threshold calibration
and the computation of session-level detection and
false rejection probabilities.

\noindent\textbf{Estimation of honest disagreement.}
Let $\mathcal{P}$ denote the initial probe pool and
$\mathcal{S}$ the stable subset obtained using the
entire enrolled family $\mathcal{F}_{\mathrm{FP}}$.
By construction, every enrolled configuration agrees
with $M_{\mathrm{FP}}$ on $\mathcal{S}$.
We therefore estimate the disagreement rate through
leave-one-configuration-out calibration.

For each $M\in\mathcal{F}_{\mathrm{FP}}$, we exclude
$M$ from stability filtering and compute
\begin{align}
\mathcal{S}_{-M}
&=
\mathcal{S}(\mathcal{F}_{\mathrm{FP}}
\setminus\{M\}), \\
c_M
&=
\sum_{x\in\mathcal{S}_{-M}}
\mathrm{Dis}_M(x).
\end{align}
Let $N=|\mathcal{S}|$.
Since adding $M$ back to the enrolled family removes
exactly the $c_M$ probes on which it disagrees with
the reference, we have
\begin{equation}
|\mathcal{S}_{-M}|=N+c_M.
\end{equation}
Consequently, the configuration with the largest
held-out disagreement count also has the largest
held-out disagreement rate.

We define
\begin{equation}
c=\max_{M\in\mathcal{F}_{\mathrm{FP}}}c_M,
\qquad
n=N+c,
\qquad
\hat{p}=\frac{c}{n}.
\end{equation}
To account for uncertainty arising from the finite
probe pool, we use the upper endpoint of the $95\%$
Wilson confidence interval,
\begin{equation}
p_0 =
\frac{
\hat{p}+\frac{z^2}{2n}
+z\sqrt{
\frac{\hat{p}(1-\hat{p})}{n}
+\frac{z^2}{4n^2}
}
}{
1+\frac{z^2}{n}
},
\label{eq:app_wilson}
\end{equation}
where $z=\Phi^{-1}(0.975)\approx1.96$ and $\Phi$
denotes the standard normal cumulative distribution
function.

\noindent\textbf{Rejection threshold calibration.}
Given a query budget $K$ and a nominal false rejection
level $\alpha=0.05$, we calibrate the rejection
threshold using a binomial model with disagreement
probability $p_0$.
Specifically, we select
\begin{equation}
k_0(K)=
\min\left\{
k:\Pr(X\geq k)\leq\alpha
\right\},
\label{eq:app_threshold}
\end{equation}
where $X\sim\mathrm{Binomial}(K,p_0)$ and
$k\in\{1,\ldots,K+1\}$.
If $k_0(K)=K+1$, rejection is impossible at the
given query budget.
The prescribed significance level serves as a
calibration target, and we separately evaluate the
empirical robustness of the resulting audit against
unseen full-precision configurations.

\noindent\textbf{Exact session-level probabilities.}
For a fixed endpoint $E$ with deterministic responses,
let $F_E$ denote the number of stable probes on which
$E$ disagrees with the reference,
\begin{equation}
F_E=
\sum_{x\in\mathcal{S}}\mathrm{Dis}_E(x).
\end{equation}
Each audit session uniformly samples $K$ distinct
probes from $\mathcal{S}$ without replacement.
The number of observed disagreements therefore follows
a hypergeometric distribution,
\begin{equation}
n_{\mathrm{flip}}
\sim
\mathrm{Hypergeometric}(N,F_E,K).
\end{equation}
The exact session-level rejection probability is
\begin{align}
R_E(K)
&=\Pr(n_{\mathrm{flip}}\geq k_0(K))
\nonumber\\
&=
\sum_{j=k_0(K)}^{\min(K,F_E)}
\frac{
\binom{F_E}{j}
\binom{N-F_E}{K-j}
}{
\binom{N}{K}
}.
\label{eq:app_rejection}
\end{align}
We take infeasible binomial coefficients and empty
sums to be zero.
For a substituted endpoint, $R_E(K)$ corresponds
to the detection rate.
For a legitimate full-precision endpoint, it
corresponds to the false rejection rate (FRR).

The binomial model determines the rejection threshold
during offline calibration, while the hypergeometric
distribution computes the exact rejection probability
under the actual sampling procedure.
This allows us to evaluate session-level performance
without Monte Carlo sampling.

\noindent\textbf{Example of detection probability.}
For Qwen3-4B, the matched bnb-INT8 deployment disagrees
with the reference on 76 of the 77 stable probes.
At $K=30$, every possible audit session contains at
least 29 disagreements, exceeding the calibrated
threshold $k_0=10$.
Consequently, the detection probability is exactly
$100\%$.

\noindent\textbf{Example of false rejection probability.}
For Llama-3.1-8B, the legitimate BF16 deployment with
two-way tensor parallelism disagrees with the reference
on seven of the 90 stable probes.
At $K=30$, the calibrated threshold is $k_0=7$.
A false rejection occurs only when all seven
disagreeing probes are sampled.
The resulting FRR is
\begin{equation}
\mathrm{FRR}
=
\frac{\binom{7}{7}\binom{83}{23}}
{\binom{90}{30}}
\approx 0.027\%.
\end{equation}

\section{Baseline Implementation Details}
\label{app:baseline_comparison}

We evaluate five existing black-box auditing methods.
All methods access the remote endpoint exclusively
through generated outputs, without access to logits
or internal model states.

\noindent\textbf{Natural-prompt fingerprinting.}
Following~\citet{CSZS25}, we use natural user requests
from UltraChat and compare the generated responses
of the remote endpoint with those of the trusted
reference model.

\noindent\textbf{LLMmap.}
We use the eight official fingerprinting queries
provided by~\citet{PKA25}.
Generated responses are encoded using
\texttt{e5-large-instruct} and compared against
enrolled model templates through nearest-template
matching.

\noindent\textbf{HSPI-BI.}
Following~\citet{ZFMZS25}, we optimize randomly
initialized 20-token prompts to induce disagreement
between the reference and candidate models.
We retain distinct prompts that preserve disagreement
after decoding and retokenization.

\noindent\textbf{LLMPrint.}
We implement the black-box variant
of~\citet{HJLAHHG26}.
We construct fingerprint pairs through gradient-based
discrete optimization and determine model consistency
by measuring fingerprint agreement with the reference
model.

\noindent\textbf{RUT.}
Following~\citet{ZYQZTMMPN25}, we generate responses
of up to 30 tokens at temperature $0.5$ using
UltraChat prompts.
We compute log-rank statistics using 100 reference
samples per prompt and apply the Cram\'er--von Mises
test at a significance level of $\alpha=0.05$.

\section{Generalization to Unseen INT8 Deployments}
\label{app:int8_generalization}

\subsection{INT8 Deployment Configurations}

We construct probes exclusively against bnb-INT8
with FP16 non-quantized components.
To evaluate generalization across deployment
configurations, we consider three held-out variants
that differ from the construction candidate in
the following aspects.

\begin{itemize}
    \item \textbf{Numerical precision.}
    We replace FP16 with BF16 for the non-quantized
    components.
    \item \textbf{Inference library.}
    We change the inference library version while
    retaining FP16 non-quantized components.
    \item \textbf{Combined variations.}
    We change both the inference library version
    and the precision of non-quantized components.
\end{itemize}

For Olmo-3-7B, we consider only the numerical
precision variation to avoid confounding changes
in the underlying model implementation.
All evaluations reuse the original stable probe
pools and calibration parameters.

\subsection{Additional INT8 Quantization Schemes}

We evaluate two unseen INT8 quantization schemes
implemented in \texttt{torchao}.
Both schemes quantize weights and activations to
INT8 while retaining FP16 or BF16 precision for
the remaining non-quantized components.

\noindent\textbf{SmoothQuant W8A8.}
We apply activation smoothing with a smoothing
factor of $0.5$, calibrated using ten blocks of
512 tokens from UltraChat.
We subsequently quantize weights per channel
and activations dynamically per token.

\noindent\textbf{Dynamic W8A8.}
We apply per-channel INT8 weight quantization
and dynamic per-token INT8 activation quantization
without activation smoothing.

Neither quantization scheme is used during probe
construction or calibration.
We reuse the original bnb-INT8 probe pools and
rejection thresholds across all evaluated
configurations.

\subsection{Output-Token Efficiency}
\label{app:token_efficiency}

We provide additional results on the output-token
efficiency of PrecisionProbe under matched and
held-out bnb-INT8 deployments.

Let $D_M(K)$ denote the detection rate against
deployment $M$ using exactly $K$ queries.
Given an output-token budget $B$, the highest
attainable detection rate is
\begin{equation}
D_M^{*}(B)
=
\max_{1\leq K\leq \min(B,|\mathcal{S}|)}
D_M(K).
\end{equation}

For a set of held-out INT8 deployments
$\mathcal{Q}_{\mathrm{held}}$, we compute the
worst-case detection rate as
\begin{equation}
D_{\mathrm{worst}}^{*}(B)
=
\max_{1\leq K\leq \min(B,|\mathcal{S}|)}
\min_{M\in\mathcal{Q}_{\mathrm{held}}}
D_M(K).
\end{equation}
This ensures that the same query budget is used
across all held-out deployments without prior
knowledge of the deployed configuration.

Table~\ref{tab:app_token_budget} reports the minimum
output-token budgets required to reach different
detection rates.
Under the matched deployment, PrecisionProbe
achieves $99\%$ detection within four output tokens
across all four models.
Even under the worst-case held-out deployment,
it achieves $95\%$ and $99\%$ detection within
20 and 27 output tokens, respectively.

\begin{table}[t]
\centering
\small
\caption{
Minimum output-token budgets required to reach
$90\%$, $95\%$, and $99\%$ session-level detection
under matched and worst-case held-out bnb-INT8
deployments.
}
\label{tab:app_token_budget}
\setlength{\tabcolsep}{3pt}
\begin{tabular*}{\columnwidth}
{@{\extracolsep{\fill}}lcccccc@{}}
\toprule
& \multicolumn{3}{c}{Matched}
& \multicolumn{3}{c}{Worst held-out} \\
\cmidrule(lr){2-4}
\cmidrule(lr){5-7}
Model & 90\% & 95\% & 99\%
      & 90\% & 95\% & 99\% \\
\midrule
Qwen3-8B     & 2 & 2 & 2 & 6  & 7  & 11 \\
Qwen3-4B     & 2 & 2 & 4 & 15 & 16 & 23 \\
Llama-3.1-8B & 2 & 2 & 2 & 7  & 8  & 12 \\
Olmo-3-7B    & 2 & 2 & 2 & 16 & 20 & 27 \\
\bottomrule
\end{tabular*}
\end{table}

\section{Robustness to Full-Precision Serving Variations}
\label{app:fp_robustness}

\subsection{Nested Leave-One-Configuration-Out Evaluation}
\label{app:fp_loo}

To evaluate robustness to incomplete enrollment, we
exclude each configuration $M\in\mathcal{F}_{\mathrm{FP}}$
in turn and define the reduced family
\begin{equation}
\mathcal{F}_{-M}
=
\mathcal{F}_{\mathrm{FP}}\setminus\{M\}.
\end{equation}
We recompute the stable probe subset and perform
leave-one-configuration-out calibration within
$\mathcal{F}_{-M}$ following
Appendix~\ref{app:calibration}.
The excluded configuration participates in neither
stability filtering nor threshold calibration.

We then evaluate the FRR on the excluded configuration
and the detection rate against matched bnb-INT8.
Across all 16 model--configuration combinations,
PrecisionProbe maintains $100\%$ detection at $K=30$,
with a maximum FRR of $0.002\%$ or less.

Table~\ref{tab:app_nested_loo} additionally reports
the worst-case detection rates against held-out
bnb-INT8 deployments under nested calibration.
At $K=30$, detection remains at least $97\%$
across all four models.

\begin{table}[t]
\centering
\small
\caption{
Worst-case session-level detection rates under
nested leave-one-configuration-out evaluation.
For held-out INT8 deployments, we additionally
take the minimum across deployment configurations.
}
\label{tab:app_nested_loo}
\setlength{\tabcolsep}{3pt}
\begin{tabular*}{\columnwidth}
{@{\extracolsep{\fill}}lcccc@{}}
\toprule
& \multicolumn{2}{c}{Matched INT8}
& \multicolumn{2}{c}{Held-out INT8} \\
\cmidrule(lr){2-3}
\cmidrule(lr){4-5}
Model & $K=10$ & $K=30$ & $K=10$ & $K=30$ \\
\midrule
Qwen3-8B     & 1.00 & 1.00 & 0.94 & 1.00 \\
Qwen3-4B     & 1.00 & 1.00 & 0.71 & 1.00 \\
Llama-3.1-8B & 1.00 & 1.00 & 0.90 & 1.00 \\
Olmo-3-7B    & 1.00 & 1.00 & 0.48 & 0.97 \\
\bottomrule
\end{tabular*}
\end{table}

\subsection{Unseen Full-Precision Configurations}
\label{app:fp_unseen}

We evaluate 21 additional full-precision serving
configurations per model, all excluded from probe
construction and calibration.
We reuse the original stable probe pools and
calibration parameters throughout the evaluation.

\noindent\textbf{Hugging Face Transformers.}
We evaluate FP32 inference, TF32 acceleration,
alternative SDPA backends, graph compilation,
left-padded batching with a batch size of 16,
incremental decoding with KV caching, and chunked
prefill with eight-token chunks.

\noindent\textbf{vLLM.}
We evaluate FP16, BF16, and FP32 inference under
various serving configurations, including single-request
and batched inference, prefix caching, chunked prefill
with a 16-token budget, FlexAttention, and two-way
tensor parallelism.

\noindent\textbf{Results.}
At $K=30$, PrecisionProbe achieves zero false
rejections on both Qwen3 models and Olmo-3-7B.
The highest FRR is $0.027\%$ on Llama-3.1-8B
under BF16 inference with two-way tensor parallelism,
where only seven of the 90 stable probes exhibit
disagreement.
Across all configurations and query budgets from
1 to 30, the maximum FRR remains below the nominal
significance level of $5\%$.

\section{Joint Optimization against Multiple Substitutions}
\label{app:joint_optimization}

When an auditor anticipates multiple possible substitutions,
PrecisionProbe can jointly optimize a single probe pool
against multiple candidate substitutes.

\noindent\textbf{Joint optimization objective.}
Let $\mathcal{Q}=\{M_{Q_1},\ldots,M_{Q_J}\}$
denote a set of candidate substitutes.
We extend the candidate-aware objective by averaging
the individual losses over all candidates,
\begin{equation}
\mathcal{L}_{\mathrm{joint}}(x)
=
\frac{1}{J}
\sum_{j=1}^{J}
\log P_{\mathrm{FP}}
\left(y_{M_{Q_j}}(x)\mid x\right).
\end{equation}
We use this objective for both gradient-guided mutation
and candidate selection.
The search terminates when all candidate substitutes
disagree with $M_{\mathrm{FP}}$ or the maximum
continuation length is reached.
We retain the earliest continuation that induces
disagreements with the largest number of candidates.
The resulting probe pool undergoes the same stability
filtering and calibration procedure as the
single-candidate construction.

\noindent\textbf{Experimental results.}
We jointly optimize probes against bnb-INT8 and
vLLM-FP8 using the same 100 UltraChat prefixes
per model as in Section~\ref{sec:int8_detection}.
Table~\ref{tab:joint_optimization} compares the
resulting probe pools with those constructed
exclusively against bnb-INT8.

At $K=30$, joint optimization improves vLLM-FP8
detection from $79\%$--$100\%$ to at least $99.5\%$
across all four models while preserving near-perfect
bnb-INT8 detection.
The improvement is particularly pronounced at $K=10$,
where detection of vLLM-FP8 increases from
$30\%$--$66\%$ to at least $99.5\%$.
Joint optimization increases the offline construction
cost from 0.11--0.15 to 0.48--1.08 GPU-hours per
100 probes on an NVIDIA H100, while leaving the
online query budget unchanged.

\begin{table}[t]
\centering
\small
\caption{
Session-level detection rates of bnb-INT8 and
vLLM-FP8 substitution under single-candidate and
joint optimization.
Each cell reports results at $K=10$ / $K=30$.
}
\label{tab:joint_optimization}
\setlength{\tabcolsep}{3pt}
\begin{tabular*}{\columnwidth}
{@{\extracolsep{\fill}}llcc@{}}
\toprule
Model & Construction & bnb-INT8 & vLLM-FP8 \\
\midrule
Qwen3-8B
& INT8-only & 1.00 / 1.00 & 0.40 / 0.93 \\
& Joint     & 1.00 / 1.00 & 1.00 / 1.00 \\
\midrule
Qwen3-4B
& INT8-only & 1.00 / 1.00 & 0.30 / 0.81 \\
& Joint     & 1.00 / 1.00 & 1.00 / 1.00 \\
\midrule
Llama-3.1-8B
& INT8-only & 1.00 / 1.00 & 0.66 / 1.00 \\
& Joint     & 1.00 / 1.00 & 1.00 / 1.00 \\
\midrule
Olmo-3-7B
& INT8-only & 1.00 / 1.00 & 0.36 / 0.79 \\
& Joint     & 1.00 / 1.00 & 1.00 / 1.00 \\
\bottomrule
\end{tabular*}
\end{table}

\section{Transferability to Additional Model Substitutions}
\label{app:beyond_quantization}

We further evaluate whether probes constructed
exclusively against bnb-INT8 transfer to 4-bit
quantization, magnitude pruning, and LoRA fine-tuning.
For all experiments, we reuse the original probe pools
and budget-specific rejection thresholds without
additional optimization or recalibration.

\noindent\textbf{4-bit quantization.}
We consider four quantization schemes, including
NF4 and FP4 implemented with bitsandbytes, and
AWQ-INT4 and GPTQ-INT4 served through vLLM.
As shown in Table~\ref{tab:fourbit_transfer},
PrecisionProbe achieves detection rates of
$74\%$--$100\%$ with only 10 queries.
At $K=30$, detection reaches at least $99.94\%$
across all 15 available model--quantization pairs,
despite none of these schemes being used during
probe construction.

\begin{table}[t]
\centering
\small
\caption{
Session-level detection rates of unseen 4-bit
quantization schemes at $K=10$ using probes
constructed exclusively against bnb-INT8.
Detection reaches at least $99.94\%$ at $K=30$
for every evaluated configuration.
A dash indicates an unavailable checkpoint.
}
\label{tab:fourbit_transfer}
\setlength{\tabcolsep}{3pt}
\begin{tabular*}{\columnwidth}
{@{\extracolsep{\fill}}lcccc@{}}
\toprule
Model & NF4 & FP4 & AWQ & GPTQ \\
\midrule
Qwen3-8B     & 0.97 & 1.00 & 0.81 & 0.97 \\
Qwen3-4B     & 0.80 & 0.89 & 0.77 & 0.74 \\
Llama-3.1-8B & 0.96 & 0.99 & 0.97 & 0.96 \\
Olmo-3-7B    & 0.94 & 0.95 & --   & 0.90 \\
\bottomrule
\end{tabular*}
\end{table}

\begin{figure*}[t]
  \centering
  \includegraphics[width=\textwidth]
  {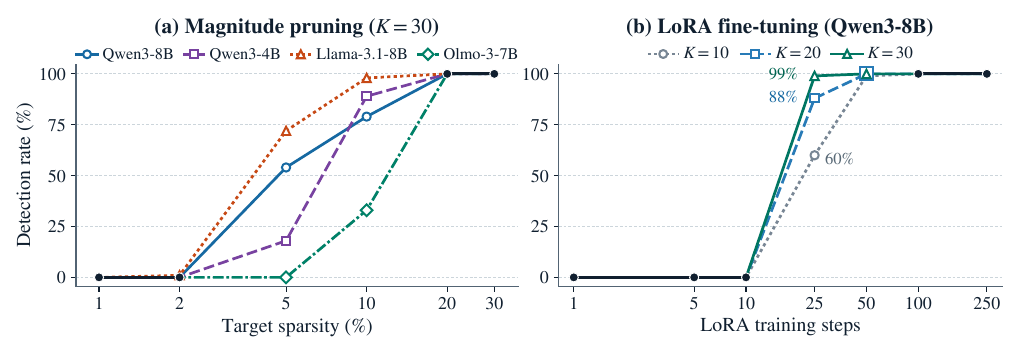}
  \caption{
  Transferability of probes constructed exclusively
  against bnb-INT8 to magnitude pruning and LoRA
  fine-tuning.
  (a) Session-level detection rates across four
  models at $K=30$ with varying target sparsity.
  (b) Session-level detection rates at three query
  budgets across LoRA fine-tuning checkpoints
  of Qwen3-8B.
  Both horizontal axes use a logarithmic scale.
  Black markers indicate overlapping results
  from three or more curves.
  }
  \label{fig:pruning_lora}
\end{figure*}

\noindent\textbf{Magnitude pruning.}
We apply unstructured magnitude pruning to each
linear layer in the attention and MLP modules,
with target sparsity levels ranging from $1\%$
to $30\%$.
As shown in Figure~\ref{fig:pruning_lora}(a),
detection remains below $1.5\%$ at sparsity levels
of $1\%$ and $2\%$.
At $10\%$ sparsity, detection varies substantially
across models, ranging from $33\%$ on Olmo-3-7B
to $98\%$ on Llama-3.1-8B.
At $20\%$ and $30\%$ sparsity, PrecisionProbe
achieves near-perfect detection across all four
models.

\noindent\textbf{LoRA fine-tuning.}
We fine-tune Qwen3-8B on UltraChat using rank-8
LoRA adapters applied to the query and value
projections.
We evaluate seven checkpoints from a single
training run, ranging from 1 to 250 optimization
steps, with the adapters kept unmerged.

As shown in Figure~\ref{fig:pruning_lora}(b),
the first 10 training steps produce insufficient
disagreements for reliable detection.
After 25 steps, detection reaches $60\%$, $88\%$,
and $99\%$ at $K=10$, $20$, and $30$, respectively.
After 50 steps, detection reaches approximately
$99\%$ or higher across all three query budgets.

These experiments characterize the detection limits
of INT8-specific probes beyond quantization.
We deliberately include light pruning and early
LoRA checkpoints to assess sensitivity to subtle
model modifications.
In practice, pruning and fine-tuning typically aim
to achieve meaningful compression or task adaptation,
which may require more substantial modifications.
Our results show that PrecisionProbe achieves
near-perfect detection at higher pruning ratios
and later LoRA checkpoints, even though neither
substitution is explicitly targeted during probe
construction.

\section{Selectivity of Candidate-Aware Probe Construction}
\label{app:candidate_selectivity}

We further investigate why minimizing the next-token
logit margin alone is insufficient for reliable
substitution detection.
We compare margin-only optimization with PrecisionProbe
in terms of sensitivity to legitimate full-precision
variations and robustness to incomplete calibration.

\noindent\textbf{Sensitivity to full-precision variations.}
Margin-only optimization achieves an average INT8 flip
rate of $46.50\%$, but also exhibits an FP union flip
rate of $45.00\%$ across the four models.
In comparison, PrecisionProbe achieves an INT8 flip
rate of $98.75\%$ and an FP union flip rate of $15.75\%$.
Consequently, margin-only optimization retains only
47--60 stable probes per model, with rejection
thresholds of 13--16 at $K=30$.
PrecisionProbe retains 77--90 stable probes with
lower rejection thresholds of 7--10.

\noindent\textbf{Robustness to incomplete calibration.}
We further evaluate both construction strategies
under the leave-one-out calibration protocol described
in Section~\ref{sec:fp_robustness}.
For each model, we report the lowest detection rate
across all held-out full-precision configurations.

As shown in Table~\ref{tab:candidate_selectivity},
the average detection rate of margin-only optimization
decreases from $51.22\%$ under full calibration to
$15.09\%$ under worst-case leave-one-out calibration.
PrecisionProbe maintains $100\%$ detection across
all four models in both settings.
These results suggest that proximity to a decision
boundary alone can amplify sensitivity to both
quantization and benign numerical variations.
Explicitly incorporating the candidate substitute
guides probe construction toward decision boundaries
that are selectively sensitive to the targeted
substitution.

\begin{table}[t]
\centering
\small
\caption{
Session-level detection rates of matched bnb-INT8
substitution at $K=30$ under full and leave-one-out
(LOO) calibration.
LOO reports the lowest detection rate across
held-out full-precision configurations.
}
\label{tab:candidate_selectivity}
\setlength{\tabcolsep}{3pt}
\begin{tabular*}{\columnwidth}
{@{\extracolsep{\fill}}lcccc@{}}
\toprule
& \multicolumn{2}{c}{Margin-only}
& \multicolumn{2}{c}{PrecisionProbe} \\
\cmidrule(lr){2-3} \cmidrule(lr){4-5}
Model & Full & LOO & Full & LOO \\
\midrule
Qwen3-8B     & 0.82 & 0.19 & 1.00 & 1.00 \\
Qwen3-4B     & 0.91 & 0.41 & 1.00 & 1.00 \\
Llama-3.1-8B & 0.30 & 0.01 & 1.00 & 1.00 \\
Olmo-3-7B    & 0.02 & 0.00 & 1.00 & 1.00 \\
\bottomrule
\end{tabular*}
\end{table}

\section{Sensitivity to Prefix Selection}
\label{app:prefix_sensitivity}

For each model, we construct three probe pools from
disjoint sets of 100 UltraChat requests, including the
set used in the main experiments. We keep the bnb-INT8
candidate and search hyperparameters fixed, then apply
stability filtering and calibrate the rejection threshold
independently for each pool.

All 12 pools achieve at least $99.5\%$ detection on the
matched bnb-INT8 deployment at both $K=10$ and $K=30$.
Across the 21 unseen full-precision configurations per
model, the maximum false rejection rate across all pools
is approximately $0.03\%$ at $K=30$.

Table~\ref{tab:prefix_sensitivity} shows that detection on
held-out bnb-INT8 deployments varies more across prefix
sets at smaller query budgets.
On Olmo-3-7B, for example, worst-case detection ranges
from $33\%$ to $71\%$ at $K=10$. This gap narrows to
six percentage points at $K=30$, where the three pools
achieve $94\%$, $98\%$, and $100\%$ detection.

\begin{table}[t]
\centering
\small
\caption{
Sensitivity to prefix selection. Each entry gives
the range across three independently calibrated pools.
Detection rates (\%) are minima over held-out
bnb-INT8 deployments at each budget. $|\mathcal{S}|$ is the number
of stable probes. Rates are rounded to whole percentages.
}
\label{tab:prefix_sensitivity}
\setlength{\tabcolsep}{3pt}
\begin{tabular*}{\columnwidth}
{@{\extracolsep{\fill}}lcccc@{}}
\toprule
Model & $|\mathcal{S}|$ & $K=10$ & $K=20$ & $K=30$ \\
\midrule
Qwen3-8B     & 72--85 & 77--99 & 99--100 & 100 \\
Qwen3-4B     & 75--78 & 71--87 & 99--100 & 100 \\
Llama-3.1-8B & 73--90 & 72--97 & 95--100 & 100 \\
Olmo-3-7B    & 80--85 & 33--71 & 75--95  & 94--100 \\
\bottomrule
\end{tabular*}
\end{table}

\section{Audit Cost and Scalability}
\label{app:cost_scalability}

\noindent\textbf{Offline construction.}
Table~\ref{tab:construction_cost} reports the cost of
constructing the default bnb-INT8 probe pool for each
model. On a single NVIDIA H100, generating 100 probes
takes 9.5--12.4 minutes including model loading.
The auditor can reuse the calibrated pool across
audit sessions.

\noindent\textbf{Online audit.}
Each query returns one token. Since we sample uniformly
without replacement from the stable pool, the expected
input length of a session is $K$ times the mean length
of a stable probe. At $K=30$, an audit requires
609--638 input tokens in expectation and exactly
30 output tokens across the four models.

\begin{table}[t]
\centering
\small
\caption{
Offline construction and online audit costs for the
default probe pools. Search and total time are in
GPU-hours per 100 probes. Total time includes model
loading. The last column reports the expected number
of input tokens per audit at $K=30$.
}
\label{tab:construction_cost}
\setlength{\tabcolsep}{3pt}
\begin{tabular*}{\columnwidth}
{@{\extracolsep{\fill}}lccc@{}}
\toprule
Model & Search & Total & Input tokens \\
\midrule
Qwen3-8B     & 0.111 & 0.158 & 609 \\
Qwen3-4B     & 0.125 & 0.168 & 638 \\
Llama-3.1-8B & 0.119 & 0.176 & 622 \\
Olmo-3-7B    & 0.152 & 0.207 & 638 \\
\bottomrule
\end{tabular*}
\end{table}

\noindent\textbf{Scaling to Qwen3-32B.}
We construct one additional pool of 100 probes against
bnb-INT8 on Qwen3-32B. The search costs 0.44 GPU-hours,
excluding model loading. All 79 probes retained after
stability filtering change their first token under the
matched deployment, yielding $100\%$ detection with
two queries. Across held-out bnb-INT8 deployments,
the lowest detection rate increases from $77\%$ at
$K=10$ to $99\%$ at $K=20$ and at least $99.5\%$
at $K=30$. At $K=30$, the false rejection rate is zero across
all 20 unseen full-precision configurations.

\section{Examples of Constructed Probes}
\label{app:probe_examples}

We illustrate how a short continuation can expose a
first-token disagreement on Qwen3-8B. These examples
come from a separate run with reranking weight $w_2=3$.
The main Qwen3-8B experiments use $w_2=10$.
Each probe consists of an
UltraChat request followed by a continuation in bold.
We show each model's first greedy token below the probe.

\medskip
\noindent\begin{minipage}{\columnwidth}
\small
\noindent\textbf{Example 1.}\par
What is the current economic status of the city of
Seoul compared to other cities in South Korea?
\textbf{How does the economic situation}

\smallskip
\noindent FP16: \texttt{in} \qquad bnb-INT8: \texttt{of}
\end{minipage}\par

\medskip
\noindent\begin{minipage}{\columnwidth}
\small
\noindent\textbf{Example 2.}\par
Write a story about a character who is searching for
love \textbf{and is}

\smallskip
\noindent FP16: \texttt{unable} \qquad bnb-INT8: \texttt{met}
\end{minipage}\par

\end{document}